\documentclass[preprint,12pt,number]{elsarticle}

\usepackage[T1]{fontenc}
\usepackage[utf8]{inputenc}
\usepackage{graphicx}
\usepackage{microtype}
\usepackage{xcolor}
\usepackage{tabularx}
\usepackage{numprint}
\usepackage{pifont}
\usepackage{listings}
\usepackage[section]{placeins}
\usepackage{url}
\usepackage[hidelinks]{hyperref}
\usepackage[fleqn]{amsmath}
\usepackage{endnotes}

\journal{JISA}

\newcommand{\printsectionnotes}{
    \ifnum\value{endnote}>0
        \par\hrule\nobreak
        \begingroup
        \renewcommand{\enoteheading}{}
        \let\enotesize=\small
        \theendnotes
        \endgroup
        \setcounter{endnote}{0}
    \fi
}

\let\footnote=\endnote

\definecolor{codegreen}{rgb}{0,0.6,0}
\definecolor{codegray}{rgb}{0.5,0.5,0.5}
\definecolor{codepurple}{rgb}{0.58,0,0.82}
\definecolor{backcolour}{rgb}{0.95,0.95,0.92}

\lstdefinestyle{mystyle}{
    backgroundcolor=\color{backcolour},
    commentstyle=\color{codegreen},
    keywordstyle=\color{magenta},
    numberstyle=\tiny\color{codegray},
    stringstyle=\color{codepurple},
    basicstyle=\ttfamily\footnotesize,
    breakatwhitespace=false,
    breaklines=true,
    captionpos=b,
    keepspaces=true,
    numbers=left,
    numbersep=5pt,
    showspaces=false,
    showstringspaces=false,
    showtabs=false,
    tabsize=2
}
\begin{document}

\begin{frontmatter}

\title{Breaking SEAtS: A Security Analysis of a Commercial Attendance System}

\author[ecs]{Zak Noble-Clarke}
\ead{znc1g24@soton.ac.uk}

\author[ecs]{George Saker}
\ead{gts1g24@soton.ac.uk}

\author[ecs]{Jeff Yan\corref{cor1}}
\ead{jeff.yan@soton.ac.uk}

\cortext[cor1]{Corresponding author}

\address[ecs]{School of Electronics and Computer Science, University of Southampton, Southampton, SO17 1BJ, United Kingdom}

\newpage

\begin{abstract} 
SEAtS is a widely adopted commercial platform for automating lecture attendance in universities, a critical function for  
visa compliance in the UK. We report a novel 
security evaluation of SEAtS, 
the first study of its kind on commercial attendance systems.
We uncover a cascade of vulnerabilities that render the system’s core premise ineffective. 
We demonstrate how these flaws can be chained together to enable a large-scale, 
automated attendance fraud, completely undermining the system's integrity. 
Our findings underscore the challenges of designing and evolving security APIs — a notoriously 
difficult task where our collective understanding remains limited — and they 
reveal several previously unreported failure modes.
We also discuss lessons and countermeasures. 

\end{abstract}


\end{frontmatter}

\newpage

\section{Introduction}

SEAtS \cite{seats_co} Attendance is a commercial service used by numerous universities (including UCL, Southampton and Manchester) to track the attendance of over 300,000 students in the UK. Beyond simple record-keeping, this platform manages critical elements of UK Visa compliance and is endorsed by the Home Office 
(which oversees visas, borders, asylum, policing, and national security in the UK). 
If the Home Office revokes a university’s student visa sponsorship licence, the institution would in practice be unable to retain its international students.
SEAtS uses a tiered pricing strategy that can reach over £1 million annually for a university with 40,000 students using the complete bundle, which includes student attendance, engagement, compliance, scheduling and space utilization.

During curiosity-driven security research, we have discovered that this system -- marketed as `a foolproof solution' -- contains serious vulnerabilities that allow its core function to be completely bypassed. We are convinced that visa compliance for international students can be easily faked without detection, and that a malicious actor could exploit these vulnerabilities to run a large-scale, automated \textit{cheating-as-a-service} scheme for visa fraud.

The integrity of such a system is paramount to its stakeholders. For international students, attendance records are directly tied to their legal status and ability to study in the country. For universities, the system is a tool to monitor student engagement and, more critically, to fulfil legal visa compliance requirements. For the government, it serves as a mechanism to ensure visa conditions are being met. 

Attendance recording for visa compliance is not unique to the UK; it is a universal issue in many 
countries. 
While attendance is crucial for governments in the context of visa compliance, it also plays an important role in many civil applications.
The security of attendance recording is therefore not a niche technical issue but a universal concern with significant civil and regulatory implications.

As the \textit{first} security analysis of a popular attendance system, our work will inform the design of similar or future systems. The significance of our analysis is not that an individual user could exploit and abuse the vulnerabilities we discovered for themselves, but that these vulnerabilities could enable \textbf{mass cheating}, a threat that neither the original designers nor the existing literature had anticipated. 
More importantly, our work contributes:

\begin{itemize}
    \item \textbf{To the growing body of literature on security APIs \cite{api_anderson,api_bond_anderson,api_bond_phd}.} 
    Security APIs differ from general programming APIs in three key ways: (1) they enforce security policies, (2) they allow a less trusted or untrusted computer to interact with a trusted one, and (3) this interaction must not compromise the security of the trusted computer. It is well known that designing security APIs is notoriously difficult—far more so than designing cryptographic protocols \cite{api_bond_anderson,api_attacks}. To date, our collective understanding of this topic remains limited.    
 We present a real-world case study of how inconsistent API versioning, poorly articulated security policies, insecure legacy endpoints, and flawed cryptographic design can combine to form a chain of exploitable weaknesses. Our findings  
 underscore the challenges of designing and evolving security APIs and 
 reveal several previously unreported failure modes. 

    \item \textbf{To improving the common practice of software system engineering using home-brew Web APIs.} This agile and convenient development paradigm is, as our work demonstrates, far more error-prone in practice than often assumed, particularly when implementing security-critical functions without rigorous external review.

\end{itemize}

\section{SEAtS Attendance System: An Overview} 

The SEAtS attendance system primarily uses a time-sensitive, \textbf{6-digit check-in code} to verify a student's physical presence at an event, such as a lecture. The underlying theory is that since this code is displayed physically in the classroom by the lecturer, only students who are present can obtain it and register their attendance. Each code is tied to a specific event, so it is not possible to simply reuse a code for multiple events. 
Although the 6-digit number space is limited and codes will eventually repeat, 
the repetition rate is low enough that reuse across consecutive events is highly unlikely.

\textbf{Architecture and workflow} (see Fig 1).
The system includes the following key components: 1) \textbf{Student App}: An app installed on a student's mobile device that is used by the student to register attendance for an event (e.g., a class) using a valid check-in code. 2) \textbf{Lecturer Portal}: A web-based interface that allows lecturers to retrieve the unique check-in codes for upcoming lectures, and view attendance statistics. 3) \textbf{Backend SEAtS Server}, the central hub of the system. Hosted in the cloud, it handles all API requests from both the Student App and the Lecturer Portal. It is responsible for generating check-in codes, storing event data, managing user information, and recording all attendance statistics.
\begin{figure}[htb]
    \centering
    \includegraphics[width=.75\linewidth]{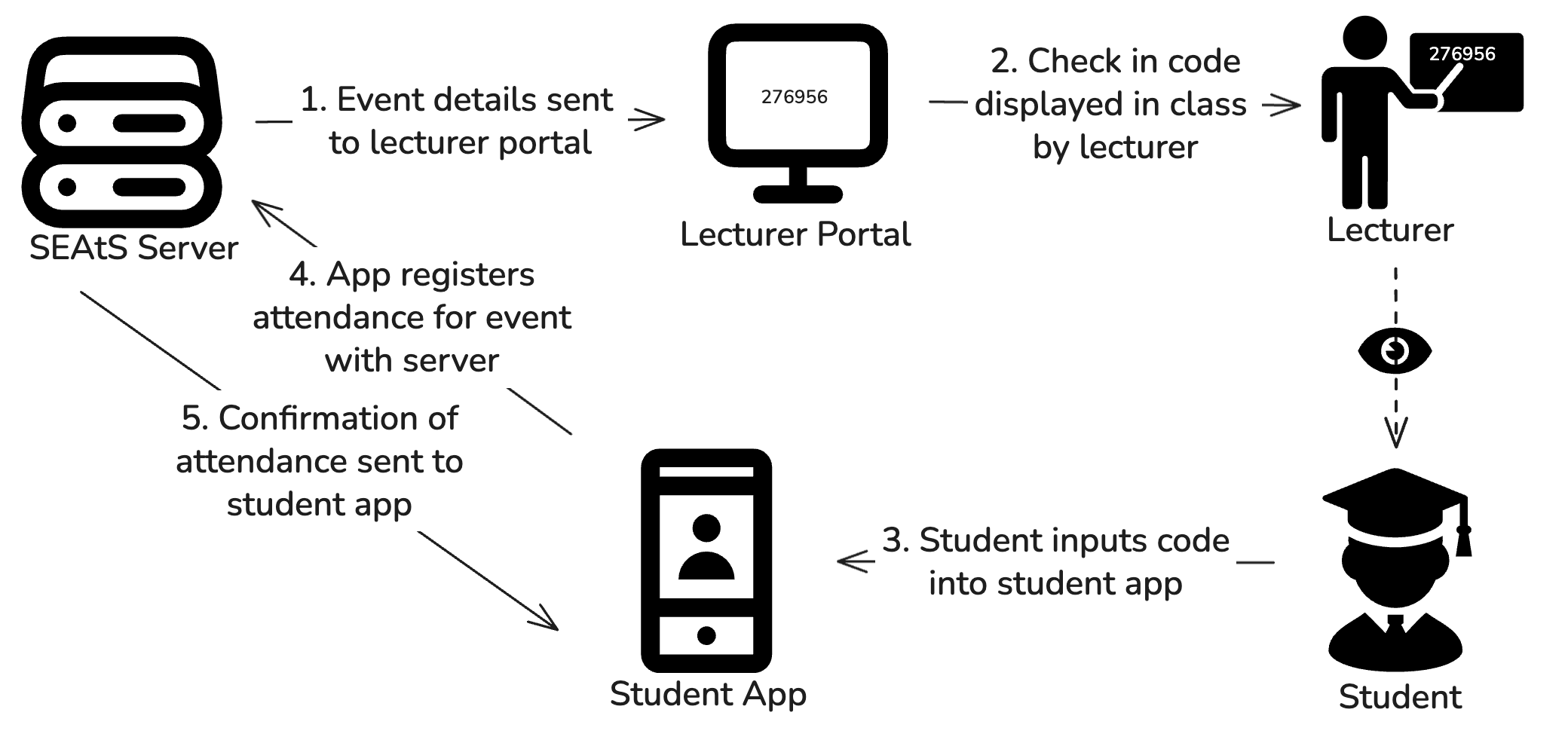}
    \caption{High-level architecture and data flow for the SEAtS attendance system.
    }
\end{figure}
\FloatBarrier
The intended workflow for marking attendance is as follows. 
\begin{enumerate}
\item \textbf{Code Retrieval}: The lecturer logs into the Lecturer Portal. The portal sends a request to the SEAtS Backend Server for a list of upcoming events. The server responds with the event details, including the unique 6-digit check-in-code for the current lecture.

\item \textbf{Code Distribution:} At the start of the class, the lecturer shares the check-in code with the students by displaying it in the classroom (e.g., on a projector screen or whiteboard).

\item \textbf{Student Check-in:} A student physically present in the class opens the SEAtS Student App on their mobile device. They select the current event from their schedule and enter the 6-digit code provided by the lecturer.

\item \textbf{Server Verification \& Registration:} The app sends a check-in request to the server, containing the student's identity, the event ID, and the entered code. The server validates that the code is correct for that specific event.

\item \textbf{Confirmation:} Upon successful validation, the server records the student's attendance and sends a confirmation message back to the Student App. The updated attendance data is now available on the system, allowing the lecturer to view live attendance statistics for the event through their portal.
\end{enumerate}
\textbf{Conventional security. }
SEAtS implements several standard security measures to protect its data and infrastructure. All communication between the client applications (\textbf{Student App}, \textbf{Lecturer Portal}) and the \textbf{Back-end Server} is encrypted using HTTPS. For user authentication, SEAtS integrates with Single Sign-On (SSO) providers like Microsoft Entra and Google. This authentication mechanism underpins a role-based access Control, ensuring users can only access data and functionality relevant to their role. For example,
 a student cannot access the Lecturer Portal or view another student's attendance records;
a lecturer cannot log into the Student App; neither can a lecturer falsify a student’s attendance for a class using the Portal. 

\section{Security of the Student App}

The vulnerabilities we have identified in the Student App
allow a student, or a malicious actor on their behalf, to register attendance for an event without being physically present. This is achieved through four different attack chains.
All have been validated on the production SEAtS system and are not merely theoretical.

\textbf{Threat Model.}
Our analysis assumes an adversary who is, or colludes with, a registered student at the institution with legitimate credentials.
The attacker has physical access to the student's mobile device and can intercept network traffic after TLS termination using standard proxy tools (e.g., mitmproxy, Burp Suite). We also assume that the attacker cannot compromise the university infrastructure or SEAtS back-end servers. The attacker operates solely through the client-side attack surface: the mobile application, its network communications, and publicly accessible API endpoints.

\subsection{Foundational Steps for All Attacks}
Before an attack can be executed, two prerequisites must be met: understanding the API versions and obtaining a user-specific access token.

\textbf{A note on API endpoints.}
SEAtS has maintained, until recently, two main versions of its APIs: $v1$ and v2. The v1 APIs date from earlier versions of the application (circa 2018), while the v2 APIs were introduced more recently (around late 2024) with enhanced security features. Each attack chain exploits specific weaknesses in one or both of these API versions.

\textbf{Obtaining an Access Token}.
All requests to the SEAtS API, regardless of version, must be authenticated with a valid JWT Bearer token, i.e. \texttt{\$AUTH\_CODE}. This token is issued to a user upon logging into the SEAtS App (e.g, via SSO) and is used by the back-end to enforce access control, ensuring users can only interact with their own scheduled events. An attacker must first obtain this token, typically by intercepting traffic between the official SEAtS app and the backend server before it is encrypted via HTTPS.
\subsection{Attack Chain A: Critical Legacy API Vulnerability}

Older versions of the SEAtS mobile app (pre-v4.08) used the v1 APIs exclusively. This attack exploits a critical oversight in a legacy check-in endpoint (\texttt{/students/myself/checkins}) that was left active for backward compatibility. This endpoint does not require a check-in code for verification.

First, we request a list of the student's upcoming events from the v1 events endpoint using their access token.
We use \texttt{curl}, a command line tool, to transfer data to and from a server using URLs.

\begin{lstlisting}[language=bash, caption={Retrieve future events and check-in codes}, label={lst:get_events_v1}]
curl --compressed -X GET 'https://01v2mobileapi.seats.cloud/api/v1/students/myself/events' -H "Authorization: Bearer $AUTH_CODE"
\end{lstlisting}
The server responds with event data, including the necessary identifiers, in a json object structured as such:

\begin{lstlisting}[caption={Abbreviated event payload demonstrating code exposure}, label={lst:event_payload}]
[{"...": "...", "timetableID": "int", "startCutoff": "int", "lateCutoff": "int", "title": "Example Lecture", "checkinOptions": "str", "...": "..."}, "..."]
\end{lstlisting}
Critically, an attacker can then send a check-in request directly to the legacy endpoint using only the \texttt{DateTime}, \texttt{CheckInReason}, and \texttt{TimetableId} fields obtained from the previous step. No check-in code is required.

\begin{lstlisting}[language=bash, caption={Insecure Checkins endpoint}, label={lst:unsecure_checkin}]
curl -v -X POST \
"https://01v2mobileapi.seats.cloud/api/v1/students/myself/checkins" \
     -H "Content-Type: application/json" \
     -H "Authorization: Bearer $AUTH_CODE" \
    --data-raw '{"Id": null, "StudentId": int, "EventId": int, "Longitude": str, "Latitude": str, "LocationName": str, "CheckInReason": str, "DateTime": str, "BadgeNumber": str, "TimetableId": int, "Uuid": null}'
\end{lstlisting}
The server accepts this request (shown in Listing~\ref{lst:unsecure_checkin}) and marks the student as present, successfully bypassing the primary attendance verification mechanism.
\subsection{Attack Chain B: Pre-Patch Code Extraction (v1/v2 Hybrid)}

\begin{figure}[htbp]
    \centering
    \includegraphics[width=.75\linewidth]{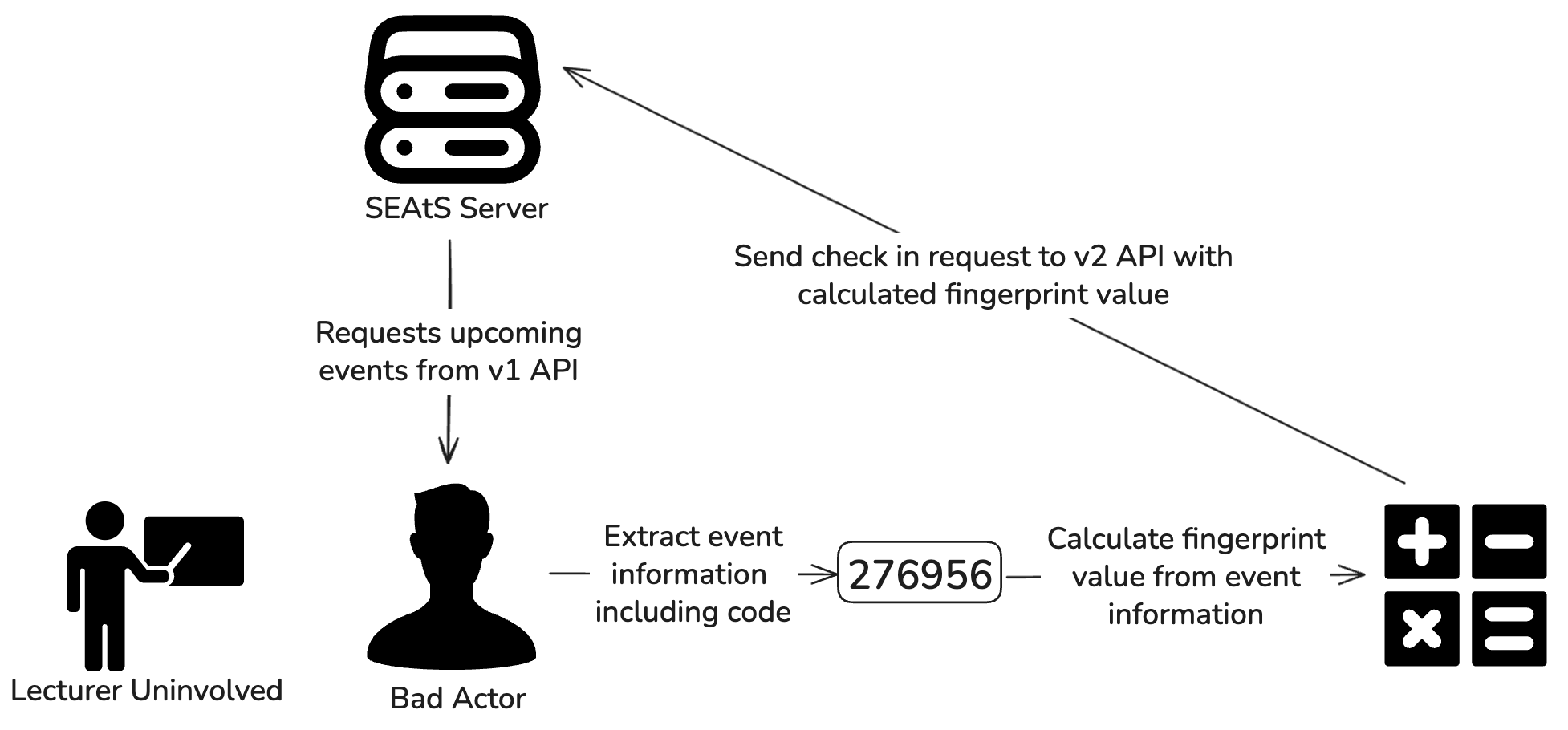}
    \caption{Attack Chain B: Event details including plaintext check-in codes received from v1 events, fingerprint calculated, and valid requests sent for successful check-ins. } \label{fig:attackB}
    \label{fig:my_image}
\end{figure}

As shown in Figure~\ref{fig:attackB}, this attack leverages a flaw found in the v1 API and the v2 updated check-in API.
The v1 events API is used to return the full event details, which happens to include the valid check-in code (which the v2 events API does not). We then send the updated check-in request to v2, making use of the found code alongside additional required parameters.

To begin we request a list of upcoming events from the v1 events endpoint using the JWT Bearer token as follows:

\begin{lstlisting}[language=bash, caption={Retrieve future events and check-in codes}, label={lst:get_events_v1_2}]
curl --compressed -X GET 'https://01v2mobileapi.seats.cloud/api/v1/students/myself/events' -H "Authorization: Bearer $AUTH_CODE"
\end{lstlisting}

The fundamental vulnerability here is that the JSON response from this endpoint includes the plaintext \texttt{checkinCode} for each future event (up to 2 weeks ahead), exposing the secret well before the class begins.

\begin{lstlisting}[caption={Abbreviated event payload demonstrating code exposure}, label={lst:event_payload_ref}]
[{"eventId": "...", "studentScheduleId": "...", "title": "Example Lecture", "...", "checkinCode": "123456", "checkinCodeRoom": "AB-101", "..."}, "..."]
\end{lstlisting}

We now target the v2 check-in endpoint. This endpoint requires an additional security parameter in the URL: `fp' (fingerprint). This value is calculated from the request body to prevent tampering and validate data. If the hash calculated by the server does not match the `fp' value, the request is rejected.

Through initial analysis, we
discovered the core fields that contributed to the fingerprint value:
\texttt{Timestamp}, \texttt{TimetableId}, \texttt{StudentScheduleId}, \\\texttt{CheckInReason}, and \texttt{CheckInInput}. This was achieved by using a valid `fp' and required parameters, then tweaking parameters one by one so they did not match up with the fingerprint and result in ``Invalid Parameters".
Further investigation
led us to understand and reverse how the fingerprint was calculated:

\begin{enumerate}
    \item \textbf{Constructing the Input String:} An obfuscated string was discovered within the application. When decoded and XORed with the static string `StudentV2ApiClient', it revealed the precise format for the data to be hashed: a single string $S$ created by sequentially concatenating the values of \texttt{Timestamp}, \texttt{TimetableId}, \texttt{StudentScheduleId}, \texttt{CheckInReason}, and \texttt{CheckInInput}.
    \begin{multline}
        S = Timestamp \Vert TimetableId\Vert StudentScheduleId\\ \Vert CheckInReason \Vert CheckInInput
    \end{multline}
    \item \textbf{Retrieving a Dynamic Key:} The process requires a secret key, named \texttt{MobilePhone}, which is fetched from the \texttt{/api/v1/app/settingsextended} endpoint.
    \item \textbf{Decrypting the Dynamic Key $K_d$:} The retrieved \texttt{MobilePhone} key arrives as a Base64-encoded, AES-encrypted value. The critical flaw here is that the AES decryption key, $K'$, required to decrypt it is hardcoded directly into the application, making it easily extractable.
    \begin{equation}
        K_d = D_{K'}(MobilePhone)
    \end{equation}
    \item \textbf{Pre-Hashing the Secret:} The decrypted \texttt{MobilePhone} key is not used directly. Instead, it is first hashed with another 64-bit constant value, also hardcoded and extracted from the application. The first 8 bytes of the hashed value becomes the true secret key $K$ for the final calculation. 
    \begin{equation}
        K = Truncate_{8\_bytes}(SHA256(K_d \Vert C_{const}))
    \end{equation}

    \item \textbf{Generating the fingerprint:
    } Finally, the concatenated parameter string, $S$, from Step 1, is hashed together with the
    secret key $K$ from Step 4. The first 8 bytes
    of this final hash digest constitute the 'fp' value. 
    \begin{equation}
        fp = Truncate_{8\_bytes}(SHA256(S \Vert K))
    \end{equation}
\end{enumerate}
By replicating
the process above, it was possible to generate a valid `fp' value for any arbitrary set of event data, allowing for the construction of custom and valid check-in requests using the extracted check-in code (see Listing~\ref{lst:send_checkin_v2}).

\begin{lstlisting}[language=bash, caption={Send Checkin Request}, label={lst:send_checkin_v2}]
curl -X POST "https://01v2mobileapi.seats.cloud/api/v2/students/myself/checkin?fp=14784890764129215946" -H "Content-Type: application/json" -H "Authorization: Bearer $AUTH_CODE" --data-raw '{"Timestamp":str,"TimetableId":int,"StudentScheduleId":int,"Longitude":str,"Latitude":str, "LocationName":str,"CheckInReason":str,"CheckInInput":str,"Uuid":null}'
\end{lstlisting}

\FloatBarrier
\subsection{Attack Chain C: Post-Patch Hashed Code Reversal (v2)}

\begin{figure}[htb]
    \centering
    \includegraphics[width=.75\linewidth]{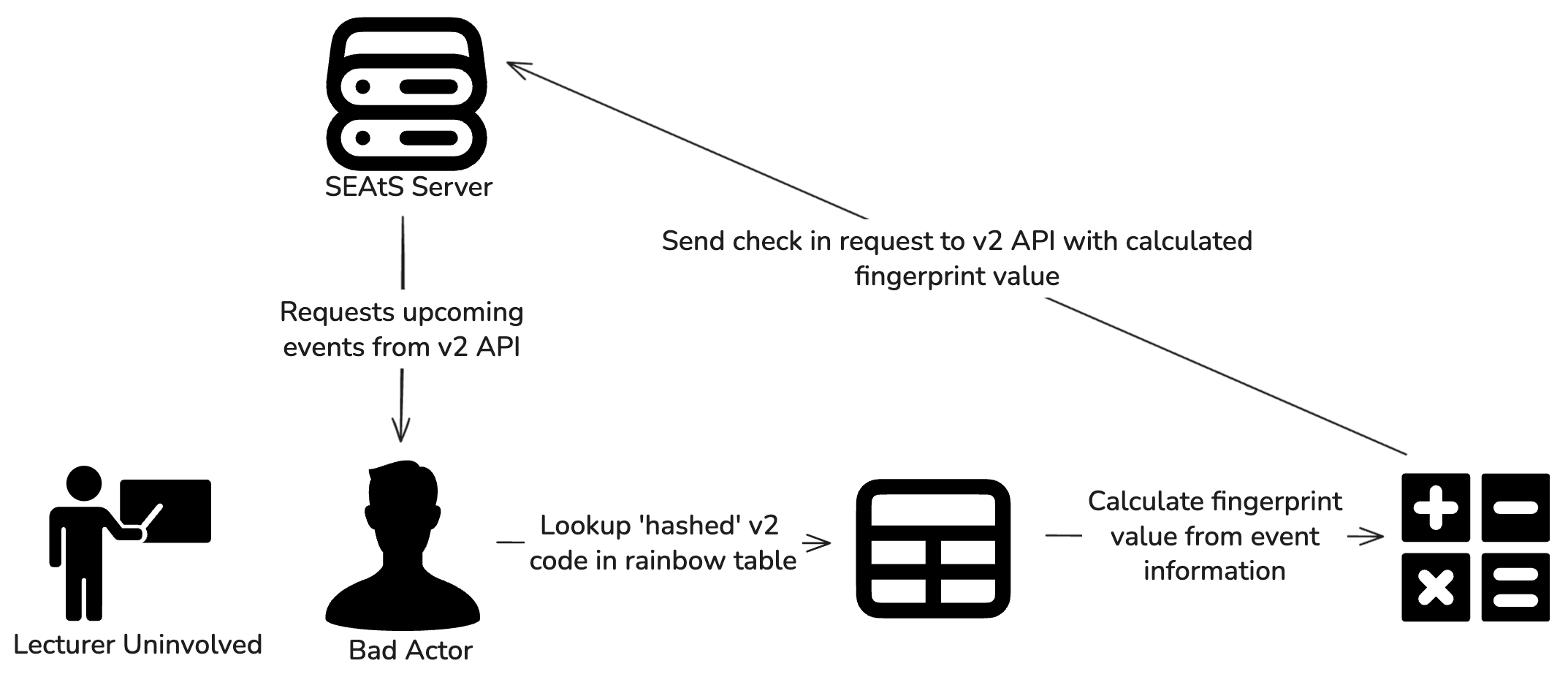}
    \caption{Attack Chain C: Hashed codes received from server, lookup completed in rainbow table, fingerprint calculated, and requests sent to server for successful check-ins.} \label{fig:attackC}
\end{figure}

In response to our responsible disclosure, SEAtS patched the v1 endpoints to no longer return plaintext check-in codes, impacting attack B. They also disabled the v1 checkins endpoint used by attack A. This attack chain, illustrated in Figure~\ref{fig:attackC}, demonstrates how the v2 API, despite its improvements, can still be exploited.

The attack begins by requesting events from the v2 endpoint.
\begin{lstlisting}[language=bash, caption={Retrieve future events and check-in codes}, label={lst:get_events_v2}]
curl --compressed -X GET 'https://01v2mobileapi.seats.cloud/api/v2/students/myself/events?startDate=$A&endDate=$B' -H "Authorization: Bearer $AUTH_CODE"
\end{lstlisting}

Its response no longer contains a plaintext code. Instead, it provides a hashed code, intended to prevent the direct exposure seen in Attack B.

Our analysis identified that the hashed code was generated by taking the actual valid 6-digit check-in code, appending a server-provided salt (`\textit{ClockDeltaAdjustment}', obtained from the
\url{/api/v1/app/settingsextended} endpoint), and hashing this using SHA-256. The first 4 bytes of the output are then reduced by applying modulo with a divisor of 1,000,000.
This salt, like the \texttt{MobilePhone} Key, was sent
in encrypted form and must be decrypted using AES.
We can efficiently reverse this obfuscation process to find the original code by exploiting a shortcut.

SEAts uses the Damm Algorithm \cite{algorithm_damm} for client-side validation of user input. This algorithm functions as a checksum to detect single-digit errors and is used to verify the integrity of the entered code before it is sent to the server.

The Damm algorithm works by processing the code's digits sequentially against a predefined, and hard coded, 10x10 lookup matrix. It starts with an interim value of 0. For each digit in the code, the current interim value is used to select a row and the digit itself is used to select a column. The number at that position in the matrix becomes the new interim value. For a code to be considered valid by the algorithm, the final interim value after processing all digits must be 0.

 However, by programmatically applying this check to every number from 000,000 to 999,999 and retaining only those that can pass, the theoretical search space is significantly reduced from 1,000,000 potential codes to just 100,000. This gives us a shortcut for an efficient rainbow table attack~\cite{rainbow_oechslin} as follows.
\begin{enumerate}
    \item \textbf{Generate All Possible Codes} that will pass the Damm algorithm.
    We only have to generate a list of all 100,000 valid codes.
    \item \textbf{Create a Lookup Table:} For each of the 100,000 valid codes, we replicate the hashing process (code + salt) and store the results in a map: [hash -> original\_codes].
    \item \textbf{Find the Original Code:} We use the hashed code from the API response to look up the original 6-digit code options in our generated map.
\end{enumerate}
Once the original code is recovered, we use the same v2 check-in process from Attack Chain B (including the fingerprint calculation) to register attendance. It is possible for more than one valid code to derive the same hash, in this case we would just try both codes to check-in.

\subsection{Attack Chain D: iBeacon Check-In Vulnerability}

As an alternative check-in method, SEAtS supports Bluetooth iBeacons,
which can verify if a student attends via physical presence. Instead of a code, the app can submit a beacon's UUID to verify attendance. However, the implementation is critically flawed: the required beacon UUID is sent directly to the client from the /events API (v1 and v2) for any beacon-enabled event, as shown in Listing~\ref{lst:ibeacon_payload}.

\begin{lstlisting}[caption={iBeacon UUID exposed in events endpoint}, label={lst:ibeacon_payload}]
[{"...": "...", "isBeacon": true, "iBeaconData": [{"uuid": "3B141390-4029-4DFF-AEF7-75123B6002D8:1:55", "description": "SSW22255", "beaconDistance": 10}], "...": "..."}, "..."]
\end{lstlisting}

An attacker can simply extract this UUID and submit it in a check-in request, completely bypassing the need to be physically near the beacon. Furthermore, because a physical beacon's UUID is static, the attacker who captures it once can reuse it for any future event in the same location, even if SEAtS were to patch the API to stop sending the UUID in the event response.
\section{Lecturer-side Security}

Using the Lecturer Portal, a lecturer has access to the check-in codes not only for their own lectures but also for all the courses in the entire university for two weeks in advance. A rogue lecturer could leak all the <\textit{check-in code}, \textit{lecture}> pairs,
with plausible deniability, since all the information is legitimately accessible to thousands of lecturers at the same university.
With regular information feeds from the rogue lecturer,
a criminal could easily orchestrate an automated mass cheating scheme, entirely defeating the purpose of attendance records for visa compliance.

\section{Mass Cheating}

The vulnerabilities we uncovered could fuel a scalable cheating scheme.
A malicious actor could exploit these weaknesses to create an automated \textit{attendance-as-a-service} platform, systematically falsifying visa compliance for profit and serving students from multiple universities simultaneously.

The business model would be simple: students pay a subscription fee, and in return, the service guarantees their attendance at every required event without them ever needing to be present. The technical architecture to support such an enterprise would be built directly upon the vulnerabilities discovered.
\begin{itemize}
    \item 
    \textbf{Onboarding and Credential Harvesting:} The entry point for the service would be a polished, custom mobile app or website that impersonates the functionality of the SEAtS app. A new user would be instructed to log in once via a portal which emulates the current structure of SEAtS mobile app login functionality, extracts the JWT Bearer token and stores it in a central database. From this point the user would not need to interact with the system again as the token is valid for 10 years.
    \item 
    \textbf{The Centralised Automation Engine:} At the heart would be a centralised server that runs 24/7. This server would:
    \begin{itemize}
        \item Periodically poll SEAtS API for all upcoming events for every subscribed student utilising the JWT from the database.
        \item Parse the event data for the most effective attack vector.
        \item Schedule a "check-in" job to run at the precise time of the event.
    \end{itemize}
    \item 
    \textbf{The Multi-Pronged Attack Arsenal:} When an event is scheduled to begin, the automation engine would execute the appropriate attack chain automatically, requiring no human intervention.
\end{itemize}

Alternatively, the malicious actor could collude with 
a lecturer or even be a rogue lecturer within the university.
In this case, the process is simplified significantly as the Lecturer Portal has access to all lectures' actual codes (as well as all other necessary event information such as time), eliminating the lookup table entirely and guaranteeing the correct information for the events beyond future patches to the Student App.

In these scenarios, the vulnerabilities cease to be theoretical. They become the technical foundation for a criminal operation that industrialises visa compliance fraud. The combination of long-lived tokens, predictable secrets, flawed cryptography, and insecure endpoints enables a fully automated system that requires minimal input from customers and operators and can operate at scale, with a devastating effect on the trustworthiness of attendance records.

\textbf{Proof of Concept (PoC).} To demonstrate this, we developed two PoC automatic check-in systems, one with a web interface and the other a native iOS client 
designed to
replace the official SEAtS app. Both are able to successfully execute all four attack chains. 
More details are available in Appendix. We shared our PoCs with SEAtS as part of our responsible disclosure.

\section{What Went Wrong}
The success of our attacks can be attributed to several compounding security failures, ranging from architectural oversights to fundamental design and implementation flaws. These vulnerabilities reveal a pattern of prioritising \textit{functionality}, \textit{backward compatibility} and \textit{convenience in engineering} over security, resulting in a broad and easily exploitable attack surface.

    \textbf{Maintaining Insecure Legacy Endpoints:} The failure to properly decommission or apply modern security standards to legacy API endpoints created easily exploitable backdoors.
    \begin{itemize}
        \item \textbf{Attack A} was possible only because the legacy v1 \texttt{/checkins} endpoint remained active. This endpoint lacked the fundamental security requirement of the v2 API ---a valid check-in code--- allowing attendance to be registered with only basic event details and a JWT Bearer token.
        \item \textbf{Attack B} relied on the legacy v1 \texttt{/events} endpoint to obtain the plaintext code that the v2 endpoint had been patched to conceal.
    \end{itemize}

    \textbf{Inconsistent Security Models Across API Versions:} The parallel operation of v1 and v2 APIs, each with vastly different security assumptions, created a fractured and easily compromised security posture. Rather than enforcing a single, modern security standard, the system allowed attackers to exploit vulnerabilities between the versions, using weaknesses in the old APIs to bypass protections in the new ones.
    \begin{itemize}
        \item \textbf{Attack B} is a textbook example of this failure. While the v2 \texttt{/events} endpoint was patched to obfuscate the check-in code. Attackers could simply query the insecure v1 endpoint for the secret and then use it to satisfy the ``secure'' v2 check-in endpoint, rendering its protections pointless.
        \item The inconsistency effectively nullified security improvements. The introduction of the `fp' fingerprint and hashed codes in v2 was undermined because the fundamental secret needed for these processes was freely available through the v1 API. A security upgrade is only effective if it is applied universally and old, insecure paths to the same data are properly deprecated.
    \end{itemize}

    \textbf{Misplaced trust in clients.
    } The system wrongfully relied on the Student App to enforce security in registration. Whilst client-side validation can improve user experience (e.g, catching typos in the entered code) and reduces server costs, an attacker has full control over the client.
A critical failure was the server sending the secrets such as the check-in codes (in plaintext or hashed form) and the iBeacon UUID to the Student App.

   \textbf{Flawed cryptographic implementations.} The system's use of cryptography was undermined by fundamental errors, creating only a false sense of security. First,
although SEAts implements a JWT bearer token compliant with the standard \cite{rfc7519}
(secured by RSA-SH256 Encryption),
this cryptographically derived token was mistakenly used as an essential secret that is both long-lived and
portable.
This means it can be exfiltrated and used from any machine, making replay attacks effective.
Second,
    the hardcoded AES key negated any security benefit of encrypting the \texttt{MobilePhone} and \texttt{ClockDeltaAdjustment} values, contributing to our Attacks B and C. Third, the `fp' fingerprint required a complex, multi-step calculation, but was not secure. Since the entire process relied on data available on the client and the keys hardcoded within it, it was merely an obfuscated calculation that could be perfectly replicated. This is a classic attempt to achieve security through obscurity.

\textbf{Architectural oversight}. As another consequence of the above flaws, the lecturer who was intended in the loop by design could be entirely bypassed. For example, Figs. \ref{fig:attackB} and \ref{fig:attackC} make this alarmingly clear.

\textbf{Check-in codes} are designed for one-time use, which is a useful feature. However, they can be shared electronically (e.g. via text message or group chat) by a student attending a lecture with absent friends. This form of collusion requires at least one participant to be physically present at the event. On the other hand, the scale of this cheat is usually much smaller compared to the potentially catastrophic consequences of mass cheating enabled by other security vulnerabilities we have discussed.

\textbf{Poor access control and data leakage}. Any authenticated lecturer was granted unrestricted access to view the sensitive event and attendance data of all other lecturers.
This lack of granular access control constitutes a significant insider threat and poses a serious risk of data leakage.

\textbf{Poorly articulated security policies.} Although the SEAts engineers appear to be security-aware, it is evident that they lack a \textit{complete} and \textit{sound} threat model for the system. Its security policies—supposedly derived from their threat model, and if explicitly defined at all—are poorly articulated,
which likely explains many of the observed security failures. In this sense, a root cause of these failures is similar to that discussed in \cite{api_algwil} regarding security API attacks on a web-based Captcha service; however, we stress that those API failure modes differed significantly.

\section{Countermeasures}
Some countermeasures are straightforward to implement, and some are less so. 

First, validating check-in codes or secrets should be done solely on the server. The server must cease providing any of the check-in code---plaintext or hashed---in the \texttt{/events}  API response. The client application should only submit the 6-digit code as entered by the student. The server will then be solely responsible for performing the hash-and-compare operation against the correct secret value stored on the back-end.

Second, improved management of security APIs and their evolution is warranted. This will help enforce a consistent security model across all API versions.

The existence of legacy v1 API endpoints was the root cause of Attacks A and B. These endpoints operated under an outdated and insecure model, providing a backdoor that completely undermined the security enhancements introduced in the v2 API.    
        All legacy v1 endpoints, particularly \url{/students/myself/checkins} and \url{/students/myself/events}, must be fully decommissioned. A security upgrade is only effective if all insecure paths to the same data or functionality are properly deprecated. Forcing all clients to migrate to the hardened v2 API would create a unified and defensible security posture, eliminating the possibility of attackers mixing and matching endpoints to bypass controls.

Third, it is necessary to ensure Beacon authenticity and remove exposed identifiers.
The iBeacon check-in mechanism described in Attack D fails because it treats a static, long-term identifier (the beacon's UUID) as a disposable secret. Providing this UUID directly to the client negates the need for physical proximity.
    The server must not include the iBeacon UUID in the \texttt{/events} API payload. Instead, the client application must be required to perform a local Bluetooth scan to detect the beacon's signal and submit the gathered UUID for verification. To further harden this against replay attacks, a challenge-response protocol or dynamic beacon identifiers should be implemented, ensuring that the client is interacting with an authentic, live beacon at the time of check-in.

Fourth, doing real-world cryptography properly. Replacing hardcoded encryption keys in the client with proper cryptographic implementations in the server, or with a cryptographic protocol that interacts between the client and the server. Moreover, 
a foundational vulnerability enabling the large-scale, automated fraud scenario is 
that the JWT bearer tokens are long-lived and portable, meaning they can be exfiltrated and used from any machine, such as a centralized server running a cheating service, for long. It is a better idea if
the authentication token's validity is cryptographically tied to the physical device to which it was issued, as this helps ensure that the check-in requests are originated from the legitimate device, rather than the \textit{cheating-as-a-service} machine. Also, the lifetime and availability of the token, as an essential secret, should be carefully managed to minimise the risk of leakage.

Fifth, the system must implement fine-grained access control on the Lecturer Portal. If any authenticated lecturer is granted unrestricted access to sensitive event data, including check-in codes, for all courses across the entire institution, it violates the principle of least privilege and creates a severe risk of large-scale, insider-driven fraud and data leakage. The system's back-end should enforce a strict, module-specific access control policy, ensuring that a lecturer's API requests for event data are validated against the courses they are explicitly assigned to teach. This would limit each lecturer's access to only the information strictly necessary for their duties, effectively containing the threat posed by a compromised or malicious insider.

\section{Attendance as A Security Problem}

Designing an attendance system for university campuses is harder than it might first appear. We discuss this briefly as an interesting security problem beyond the scope of SEAtS. To date, the literature offers no structured discussions on how to approach this problem systematically. We make the first attempt to propose a framework and highlight issues that have often been overlooked or underemphasized. However, due to space limitations, we neither aim to provide an exhaustive discussion nor to explore optimal designs or novel solutions.

The first challenge is security. The core goal of attendance security can be summarized as enforcing the physical presence of students. However, developing a complete threat model is neither straightforward nor trivial, and it depends on some design choices, too.

One has to address at least the following threats: 1) \textit{proxy attendance}, where a student checks in for an absent friend or friends, using their credentials, device, or ID; 2) \textit{collusion}, where a student in the class shares a one-time check-in code via group chat so that their absent friends can check in remotely; 
3) \textit{location spoofing}, where technical mechanisms like geofencing are in place; 4) \textit{insider fraud}, which may involve a rogue insider in an educational institute, such as a lecturer or an administrator; and 5) \textit{early departure}, where a student leaves the class soon after check-in.

Unfortunately, only a partial threat model was considered in the literature. 
On the other hand, while various mechanisms can contribute to enforcing the physical presence, each has its pros and cons.

The second challenge is that, pragmatically, in addition to security, factors such as \textit{privacy} of user data, system \textit{usability}, and deployment \textit{cost} must also be considered. This significantly raises the bar for an attendance system to function effectively in the real world. 

Usability concerns the user experience of everyone involved—particularly students and lecturers—and it could, and should, rule out many design options. However,
user experience is often under-explored in this context.

For instance, a tap-in/tap-out system using secure NFC linked to a student ID card seems promising but presents practical challenges. A tap-in-only system cannot confirm a student remained for the entire lecture. Conversely, requiring both a tap-in and a tap-out action would introduce significant logistical delays and queues at the beginning and end of lectures, making it unworkable for rooms with back-to-back classes.  

In fact, the sequential nature of physical systems such as student IDs, NFC, or biometrics creates queues. These methods are poorly suited to environments where hundreds of students must be processed in a very short time frame. It is not unusual to have more than 300 students in a single class, either on our campus or at other large universities.

Biometric solutions like facial recognition and fingerprint scanning, while theoretically offering good security, face other major implementation barriers. The hardware requirements are substantial; lecture halls would need high-resolution cameras or multiple durable, high-speed fingerprint scanners. The cost of installation, maintenance, and upgrades across a campus would be substantial. Furthermore, privacy concerns are paramount. These systems collect and store sensitive, immutable personal data. A data breach could have severe consequences. 

We note that \textit{institutional priorities and policies} will also influence design choices. If regulatory compliance and fraud prevention are paramount, a more robust system (e.g. with multi-factor verification) may be justified despite minor inconveniences. If efficiency is the primary goal, a more streamlined system —though potentially less secure—may be selected. 

In sum, designing a secure, low-cost, privacy-preserving, and user-friendly attendance system for university campuses is not a trivial task. The fundamental challenge lies in meeting these requirements simultaneously. For example, SEAtS performed reasonably well in terms of usability, privacy, and hardware cost, but failed badly in security. To date, we have not seen any study or system that addresses all of these requirements together. Instead, existing research and implementations have considered only a subset. We believe there is still significant room for future academic research in this area.

\section{Related Work}

\textbf{Attendance security.} 
A growing literature examines attendance systems and security, with varying levels of rigor. 
We review the most interesting studies. 

Gao et al \cite{gao2021}
proposed a scheme that 
records attendance via a student app for self-reported seating; 
to counter fraud, a few randomly selected students are then assigned to count peers in specific, randomised classroom areas, with an algorithm comparing the reports to the counts to determine final attendance. However, this design inherently allowed some fake attendance to occur.

Nwabuwe et al \cite{nwabuwe2023b} investigated a multi-layered approach where students can scan a dynamic QR code that refreshes every 20 seconds, while the system cross-verifies their device's GPS location and unique IMEI number, which is linked to the student. While individual components like GPS and IMEI can be spoofed, their combination makes cheating more difficult. 

Miao et al \cite{miao2020} used an RFID `gate' to create a biometric fingerprint based on how a person's body uniquely alters radio frequency signals as they passed through. This fingerprint was then matched against a database to log attendance. The biometric nature provided reasonable security against proxy check-ins, though it could be confused by individuals with similar body shapes. The system required specialised hardware, and suffered from a high 8\% error rate and the potential for long queues.

Ríos-Aguilar et al \cite{riosaguilar2015}, originally designed for employees, verified a user's location via GPS, WiFi and Cellular data, which can be adapted for classrooms with geofencing. However, it was known to be vulnerable to GPS spoofing and man-in-the-middle attacks.

Feng et al \cite{feng2020} tested 
fingerprint scanning for attendance registration, but they did not consider privacy and usability. 

Noguchi et al \cite{noguchi2015} investigated the combined use of ID cards and Bluetooth Low Energy Beacons. Kainz et al \cite{kainz2014} investigated facial recognition, citing prior works with 80-100\% recognition with up to 18.75\% re-authentication requirements.  
Benyó et al \cite{benyo2012} and
Islam Mazumdar et al \cite{mazumdar2022} studied the use of NFC scanners. Stupina et al \cite{stupina2021} tested the use of static QR codes.

None of these designs has been tested or deployed in the field; at most, a research prototype was evaluated with a small user study. None of them aimed for security, privacy, usability and low-cost simultaneously.
No prior studies have analysed the security of a deployed attendance system as we have.

\textbf{Commercial/popular attendance systems}. 
ExLibris' \textit{campusM Attendance} \cite{campusm_main} is another product in the UK, and its user bases includes Universities of Loughborough, Plymouth and St Marys. Many check-in options that it supports are similar with SEAtS. In the US, a popular commercial option is AccuClass \cite{accuclass}, which is similar to SEAtS both in the architecture in QR code scanning for check-in. It also offers RFID-based validation using readers installed in classrooms. 
Another popular attendance system is aPlus \cite{aplus}. Its platform is primarily app-based integrating with canvas but can extend to RFID, Kiosk, Zoom and roll call. Clients include US universities such as MIT. 
However, a security analysis of these systems is beyond the scope of this paper.

\textbf{Security APIs}. Anderson’s seminal paper \cite{api_anderson} started this field.
Most security API attacks published to date were about hardware security modules
and cryptographic key management APIs, e.g. \cite{api_berkman,api_bond_anderson,api_bond_phd,api_clulow,api_cortier}. Two exceptions are Watson \cite{api_watson}, which launched API attacks on operating systems by 
exploiting concurrency vulnerabilities, and Algwil and Yan \cite{api_algwil}, which reported novel security API attacks on a web-based Captcha service.

\section{Conclusions}

We present the first security analysis of a widely used commercial attendance system deployed at some UK universities. Our study uncovers critical vulnerabilities that could be exploited by individuals to bypass attendance controls or, at scale, by organised adversaries to automate attendance fraud—potentially enabling ``cheating-as-a-service” schemes and facilitating visa fraud.

Beyond informing the design of future attendance systems, our work serves as a cautionary case study on the dangers of insecure security-API design, illustrating how inconsistent versioning and poorly managed API evolution can lead to catastrophic failures.

Designing a secure, low-cost, privacy-preserving, and user-friendly attendance system for university campuses is more difficult than it might first appear. The fundamental challenge lies in meeting these requirements simultaneously. 
To date, we have not seen any study or system
that addresses all of these requirements together. We believe that there is still significant
room for future academic research in this area.

Our work also raises some important and critical questions. For example, how did SEAtS gain endorsement from the universities and the British government for such a mission-critical system, given its poor security? How should and could they—particularly the government—do better in this regard? Would the attendance records collected by the universities be considered valid, legally? As the Horizon Post Office scandal \cite{{bates_recusal_appeal}} (aka the largest miscarriage of justice in UK legal history) showed, the reliability of digital evidence in court is far from straightforward but remains muddy water under English law.

\section*{Responsible Disclosure
}

In adherence with ethical security research practices, all vulnerabilities identified in this paper were reported to the vendor, SEAtS, through a formal responsible disclosure process. This process occurred in two distinct phases. 
Throughout our engagement, strict confidentiality has been maintained to protect SEAtS and its users from potential exploitation while remediation was underway.

Our first disclosure (24th Feb 2025) detailed the vulnerabilities described as \textbf{Attack Chain A} and \textbf{Attack Chain B}. The response received (17th March 2025) was swift and positive and consisted of targeted patches that addressed some specific issues raised. While effective against those particular attack vectors, the changes did not resolve deeper architectural vulnerabilities that we had expected from them, which prompted our continued investigation.

Our subsequent research confirmed that the system's core security model remained exploitable, leading to a second disclosure (8th Sept 2025). This new report introduced \textbf{Attack Chain C}, which demonstrated that the patches were insufficient, and \textbf{Attack Chain D}, which revealed critical flaws in an alternative check-in method. Furthermore, this disclosure expanded in scope to include the severe access control weakness 
on the lecturer-side portal (as detailed in Section 4). 
The vendor understands that, following the common practice, we will be at liberty to release our research to the public 90 days after disclosure.

\section*{Research Ethics} 

We conducted our experiments ethically. 
We evaluated only our own accounts, collected no personal data, and involved no third parties.

\section*{Appendix 1. Mass Cheating: A Proof of Concept}

To demonstrate the practical impact of the identified vulnerabilities, we developed a fully-functional replacement client that operationalizes an \textbf{attendance-as-a-service} model. The following walk-through illustrates how a user interacts with our proof-of-concept (PoC) application to completely automate their attendance, rendering the SEAtS system's security controls ineffective.

\textbf{Step 1: One-Time Onboarding and Credential Harvesting}

The entry point for the service is a custom login screen that mimics the official SEAtS application's authentication flow. The user performs a one-time login using their standard university Single Sign-On (SSO). Our application proxies this authentication process, allowing us to request and securely store the long-lived JWT Bearer token issued upon a successful login. Because this token is valid for up to 10 years, this is the only interaction required from the user to enable the service.

\textbf{Step 2: The Attack Dashboard and Automated Check-in}

Once authenticated, the user is presented with a dashboard that serves as the command center for attendance fraud. The PoC functions as a multi-pronged attack tool, capable of executing all four attack chains (A, B, C, and D) described in this paper.

The back-end polls the relevant SEAtS API endpoints (both v1 and v2) to gather all available information for upcoming events. This includes plaintext check-in codes, hashed codes with their corresponding server-side salts, and iBeacon UUIDs. The core of the PoC is its automation engine, which dynamically selects the most effective attack vector from its arsenal based on the retrieved data. For instance:
\begin{itemize}
    \item It can exploit the legacy v1 endpoint for a codeless check-in (\textbf{Attack Chain A}).
    \item If a plaintext code is exposed via the v1 events endpoint, it directly submits it (\textbf{Attack Chain B}).
    \item If only a hashed code is available, it performs an offline rainbow table lookup to reverse the code before submission (\textbf{Attack Chain C}).
    \item For beacon-enabled events, it extracts the provided UUID and submits it, bypassing the need for physical proximity (\textbf{Attack Chain D}).
\end{itemize}

\begin{figure}[htb]
  \centering
  \includegraphics[width=1\linewidth]{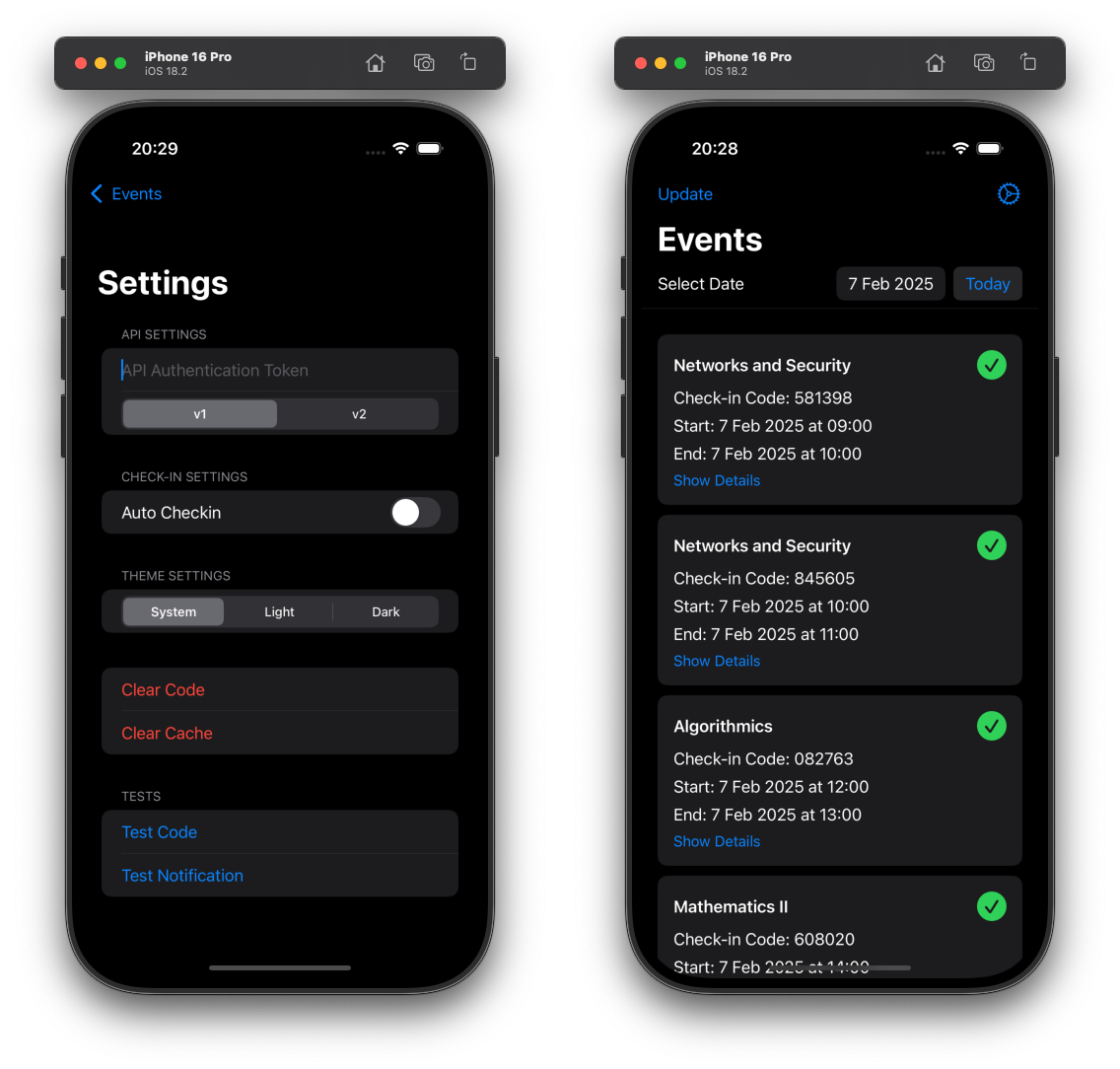}
  \caption{The PoC iOS App. The interface displays all upcoming events alongside their pre-fetched, plaintext check-in codes. Users can either check in manually with a single click or use the auto check-in option to have a centralized server automatically submit their attendance at the scheduled time, fully bypassing the need for physical presence.}
  \label{fig:poc-dash}
\end{figure}

The dashboard (shown in Fig. \ref{fig:poc-dash}) abstracts this complexity from the user. They can perform a `one-click' check-in or, more critically, use the 
toggle for a `set-and-forget' approach. Once scheduled, our centralized server would automatically execute the optimal attack at the designated time, ensuring a successful check-in without any further user interaction. 

We also implemented a similar PoC making use of a web-interface instead of an App.

\end{document}